# Unraveling a Molecular Chameleon Effect in GLUT1/GLUT5 Transport of Sugar-Functionalized Boron Clusters: A Trojan Horse Strategy for BNCT Delivery

Tiancheng Li[1], Jinlong Ren[1], Zhuang Li[1], Guangcun Shan[2,5,7,†], Ruiqin Zhang[3], Peng Zhou[6], Kunpeng Dou[1,4,†]

[1]College of Physics and Optoelectronic Engineering, Faculty of Information Science and Engineering, Ocean University of China, Qingdao 266100, China.

[2] DATAXYZ Hong Kong Lab. & Hong Kong Metropolitan University, Hong Kong SAR 999077, China

[3] Department of Physics, City University of Hong Kong, Hong Kong SAR 999077, China

[4]Engineering Research Center of Advanced Marine Physical Instruments and Equipment of Education Ministry of China & Key Laboratory of Optics and Optoelectronics of Qingdao, Ocean University of China, Qingdao 266100, China

[5] Department of Chemistry and Biochemistry, UCLA, 607 Charles E. Young Drive East, Los Angeles, California, USA

[6] Institute of Analysis, Guangdong Academy of Sciences, Guangzhou 510070, China

[7] Beijing Advanced Innovation Center for Big Data-based Precision Medicine, Beijing 100191, China.

†Corresponding authors

E-mail address: Guangcun Shan (gshan2-c@my.cityu.edu.hk), Kunpeng Dou (doukunpeng@ouc.edu.cn)

**Abstract.** Efficient intracellular boron delivery remains a central challenge in boron neutron capture therapy (BNCT). Here, glucose- and fructose-derived boron-cluster conjugates were investigated during transport through human glucose transporter 1 (GLUT1) and glucose transporter 5 (GLUT5), respectively, using potential-of-mean-force (PMF) profiles as the primary energetic evidence. Both sugar derivatives exhibited more favourable translocation characteristics than the unconjugated dianionic boron cluster, while the fructose-derived conjugate also showed an energetic advantage over natural fructose in GLUT5. Complementary analyses indicated that the conjugates were accommodated within stable transporter frameworks through localised, state-dependent responses and interacted with regions overlapping established sugar-recognition sites. Notably, the fructose conjugate displays pronounced transporter-state-dependent intramolecular adaptability — a molecular chameleon effect: it adopts higher conformational variability in the outward-facing state, while preferentially maintaining a compact conformation in the inward-facing state. These findings verify the GLUT-mediated Trojan horse mechanism for sugar-based boron delivery systems and identify a previously unrecognized chameleonic conformational adaptation that facilitates GLUT5 transport. This work provides molecular-level guidelines for the rational design of GLUT-targeted boron agents, and offers a generalizable material design strategy for targeted intracellular delivery via nutrient transporters.

**Keywords:** GLUT1; GLUT5; boron delivery; Trojan horse strategy; molecular chameleonicity; molecular dynamics

# 1. Introduction

The Trojan-horse strategy couples a therapeutic cargo to a molecular or cellular component that is preferentially recognised or recruited by the target system and has been applied across several biological scales. At the molecular level, glucagon-like peptide-1 (GLP-1)-directed delivery of the N-methyl-D-aspartate (NMDA)-receptor antagonist MK-801 enabled selective pharmacological access to GLP-1-receptor-expressing neuronal populations [1]. At the nanoscale, glucose-functionalised lipid nanoparticles have exploited tumour glucose demand to enhance the delivery of metabolic therapeutics [2]. At the cellular level, engineered chimeric antigen receptor T (CAR-T) cells have been used as vehicles to deliver functional payloads into defined tumour microenvironments [3]. Recent advances in in vivo dendritic-cell reprogramming and aggregate-selective degradation of pathological tau further illustrate the extension of analogous targeting and delivery concepts to other therapeutic settings [4–6]. Despite differences in cargo, carrier and target tissue, these approaches share a common principle: delivery can be enhanced by coupling a payload to a biological feature or pathway that is preferentially recognised, recruited or internalised by the target system. This principle provides the conceptual basis for exploiting tumour-associated nutrient uptake pathways as entry routes for therapeutic cargoes.

Boron neutron capture therapy (BNCT) requires sufficient accumulation of boron-10 ($^{10}B$) in tumour cells together with a favourable tumour-to-normal tissue distribution. Following neutron irradiation, the $^{10}B(n,\alpha)^{7}Li$ reaction produces high-linear-energy-transfer particles with micrometre-scale path lengths, making intracellular boron delivery a major determinant of therapeutic selectivity [7–9]. The established agents boronophenylalanine (BPA) and sodium borocaptate (BSH) have enabled the clinical development of BNCT but retain important delivery limitations: BSH lacks an intrinsic tumour-recognition motif, whereas BPA uptake depends largely on amino-acid transport systems, including L-type amino acid transporter 1 (LAT1), whose expression and transport capacity vary among tumours [7–10].

Tumour-associated nutrient uptake provides an alternative delivery opportunity. Sustained glucose consumption under aerobic conditions is a characteristic feature of the Warburg phenotype [11–13], and members of the solute carrier family 2/facilitative glucose transporter family (SLC2/GLUT) connect this increased demand with extracellular nutrient availability [14, 15]. Glucose transporter 1 (GLUT1) is widely upregulated in solid tumours and is associated with tumour progression and adverse clinical outcomes [16]. Glucose transporter 5 (GLUT5), the principal facilitative fructose transporter, has a more restricted physiological distribution than GLUT1, although increased expression and fructose utilisation have been reported in several malignancies, including breast cancer and acute myeloid leukaemia [17–19]. Hexose-uptake pathways have consequently been exploited in applications ranging from 2-deoxy-2-[$^{18}F$]fluoro-D-glucose ($^{18}F$-FDG) positron-emission tomography to glucose- or deoxyglucose-conjugated therapeutic systems and glucose-derived boron carriers [2, 20, 21]. Fructose-functionalised nanocarriers have likewise demonstrated that GLUT5-mediated uptake can be exploited in cancer cells [22], while related glyco-Trojan systems support the broader feasibility of sugar-transporter-mediated delivery [23].

Glucose-derived carborane conjugates developed by Matović and co-workers provide experimental support for a GLUT-targeted Trojan-horse strategy [21, 24]. Their cellular uptake was strongly influenced by the linkage and substitution pattern of the glucose–carborane conjugates [21, 24]. These experiments support the use of a monosaccharide head group to deliver a boron-containing cargo, but do not establish at the atomic level whether the conjugates retain substrate-like recognition during translocation or how the appended boron cluster affects the transport free-energy landscape.

Molecular simulations of GLUT1 and glucose transporter 3 (GLUT3) have reconstructed glucose-translocation pathways and their position-dependent free-energy profiles [25–27]. Structural, mutagenesis and inhibitor studies have further identified central-cavity residues involved in substrate recognition and alternating-access rearrangements [28–32], while recent simulations have shown that glucose anomers produce distinguishable interaction patterns within GLUT transporters [33]. Structural and biochemical studies of GLUT5 have similarly established the basis of fructose recognition and its coupling to transporter gating [34–36]. A sugar–boron conjugate presents an additional mechanistic question because its monosaccharide group must retain a substrate-compatible local environment while carrying a larger, rigid boron cluster. Its amphiphilic structure may also permit state-dependent intramolecular adaptation during passage through the transporter.

Accordingly, this study was organised around two working hypotheses: first, that the glucose- and fructose-derived conjugates retain substrate-like recognition and show more favourable translocation energetics than the unconjugated boron cluster, consistent with a GLUT-mediated Trojan effect; and second, that the fructose-derived conjugate exhibits an additional state-dependent conformational adaptation during transport through GLUT5, consistent with a chameleonic contribution [37 – 39]. To address these questions, twelve transporter–ligand systems were constructed for GLUT1 and GLUT5 in outward- and inward-facing conformations. Each transporter was examined with its corresponding natural substrate, its boron-cluster(B10) conjugate—GluB10 for GLUT1 and FruB10 for GLUT5, and dianionic $[B_{12}H_{12}]^{2-}$ (B12) (Figure 1B, D and E) [40]. Translocation energetics were compared primarily using potential-of-mean-force (PMF) profiles. The PMF trends were then interpreted using unbiased molecular dynamics (MD), steered molecular dynamics (SMD), transporter gating descriptors, dynamic cross-correlation matrix (DCCM) and community network analysis (CNA), molecular mechanics/generalised Born surface area (MM/GBSA) energetics, residue-wise binding interaction analysis, and conformational analysis. This design provided a molecular context for interpreting the GLUT1-mediated Trojan effect [21, 24], while the state-dependent conformational behaviour of FruB10 was qualitatively consistent with an additional chameleonic contribution to its transport through GLUT5.

# 2. Methods and Models

## 2.1 Molecular System Construction

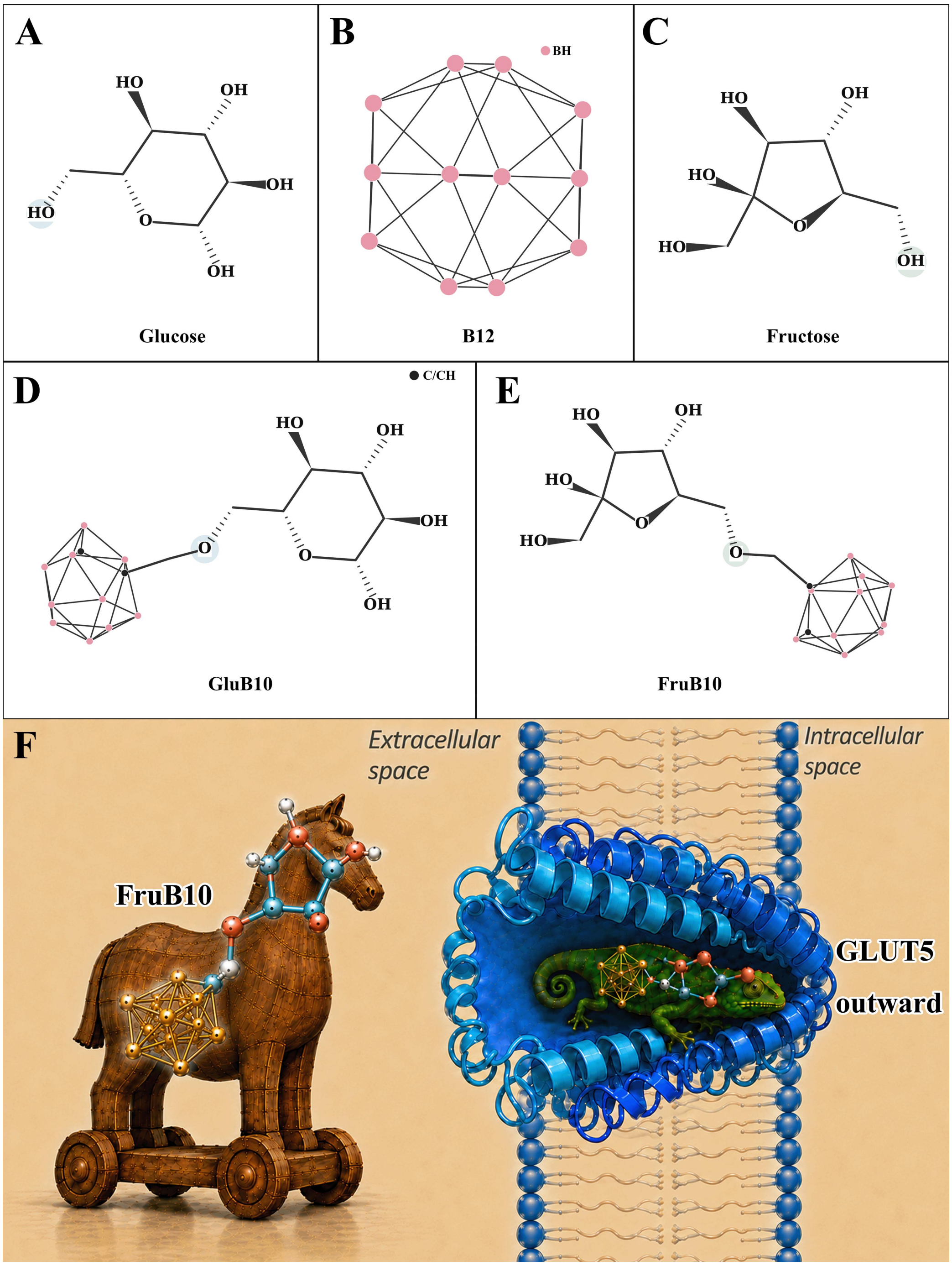

**Figure 1. Molecular structures of the investigated ligands and schematic illustration of the Trojan horse and chameleon concepts. (A) D-Glucose, (B) dianionic B12, (C) D-fructose, (D) GluB10, and (E) FruB10. Pink vertices represent BH units, whereas black vertices denote C/CH units in the carborane cage. (F) Conceptual illustration integrating the Trojan horse delivery motif with the proposed chameleon-like conformational adaptation of FruB10 within outward-facing GLUT5 embedded in a lipid membrane.**

The inward-facing conformation of human GLUT1 was taken directly from the experimentally resolved human GLUT1 crystal structure (PDB ID: 4PYP) [72], whereas the outward-facing conformation was constructed by comparative modelling using the XylE crystal structure 4GBZ as the template [41, 42]. Human GLUT5 models were generated by comparative modelling using the outward-facing rat GLUT5 structure 4YBQ and the inward-facing bovine GLUT5 structure 4YB9 as templates [34]. All comparative models were constructed using MODELLER [43]. The stereochemical quality of the generated models was evaluated by Ramachandran analysis, with 100.0% of residues located within the allowed regions. For GLUT1, two mutations present in the experimental construct were reverted to the native residues, namely Thr37 to Asn and Gln321 to Glu. No additional structural modifications were introduced.

Six protein–ligand combinations were considered: GLUT1–D-glucose, GLUT1–GluB10, GLUT1–B12, GLUT5–D-fructose, GLUT5–FruB10, and GLUT5–B12. Each combination was examined in both outward- and inward-facing conformations, yielding a total of twelve molecular systems. The initial structures of D-glucose, D-fructose, and B12 were obtained from PubChem [44]. The GluB10 structure was derived from the previously reported glucose–boron conjugate [21], whereas the FruB10 analogue was constructed according to the corresponding linkage position and bonding pattern of GluB10 (Figure 1).

Initial protein–ligand binding configurations were generated by molecular docking using smina and DiffDock [45, 46]. Considering the non-standard boron-containing chemistry of B10, the two docking approaches were used to generate and cross-check plausible initial binding poses rather than relying on a single docking engine. The docking region was centred on the experimentally characterised substrate-binding region of the corresponding transporter. The resulting poses were subsequently used as the starting protein–ligand configurations for membrane-system construction.

The protein–ligand complexes were embedded in 1-palmitoyl-2-oleoyl-sn-glycero-3-phosphocholine (POPC) lipid bilayers using CHARMM graphical user interface (CHARMM-GUI) [47] and described within the CHARMM36 protein and lipid force-field framework [48, 49]. The membrane systems had lateral dimensions of approximately $110 \times 110$ $Å^2$, with a minimum aqueous padding of 50 Å on each side of the membrane. The systems were solvated using the three-site transferable intermolecular potential (TIP3P) water model [50], and NaCl was added to a concentration of 0.15 M. The membrane-embedded complexes were then subjected to equilibration and molecular dynamics simulations as described below.

## 2.2 Molecular Dynamics Simulations

All molecular dynamics (MD) simulations were performed using GROMACS [51] under periodic boundary conditions. The outward-facing protein–ligand systems were first subjected to the standard six-step equilibration protocol generated by CHARMM-GUI, with the default restraint-release scheme retained without substantive modification. Long-range electrostatic interactions were treated using the particle mesh Ewald (PME) method [52] with a real-space cutoff of 1.2 nm, whereas van der Waals interactions were treated using a force-switching scheme between 1.0 and 1.2 nm. Bonds involving hydrogen atoms were constrained using the linear constraint solver (LINCS) algorithm [53], allowing an integration time step of 2 fs.

Following equilibration, each outward-facing system was subjected to a 100 ns unbiased MD simulation in the isothermal–isobaric (NPT) ensemble at 310.15 K and 1 bar. Temperature was maintained using the velocity-rescaling thermostat [54] with a coupling constant of 1.0 ps, while pressure was controlled using a semi-isotropic C-rescale barostat [55] with a coupling constant of 5.0 ps and a compressibility of $4.5 \times 10^{-5}$ $bar^{-1}$.

To generate the corresponding inward-facing protein–ligand complexes, the equilibrated outward-facing systems were driven toward the inward-facing MODELLER structures by a 30 ns targeted molecular dynamics (TMD) procedure applied to the protein Cα atoms, following the previously reported strategy for GLUT1 conformational transitions [25, 27, 56]. The resulting inward-facing complexes were then directly subjected to an additional 100 ns unbiased MD simulation under the same production conditions, without repeating the six-step equilibration procedure. At least three independent unbiased MD simulations were performed for each transporter–ligand system to assess the reproducibility of the observed conformational behaviour.

## 2.3 Steered Molecular Dynamics and PMF Calculations

Steered molecular dynamics (SMD) simulations [57] were performed to generate continuous ligand-translocation pathways along the membrane-normal direction. A harmonic pulling potential with a force constant of 1500 kJ $mol^{-1}$ $nm^{-2}$ was applied at a constant velocity of 0.1 nm $ns^{-1}$. The pulling coordinate was defined relative to a reference group consisting of four Cα atoms located in relatively stable helical regions of the transporter. For the B10 conjugates (GluB10 and FruB10), the pulling group was defined according to the transport direction: the centre of mass (COM) of the ten boron atoms was used for outward pulling, whereas the COM of the sugar ring was used for inward pulling. For B12 and the natural substrates D-glucose and D-fructose, the COM of the entire ligand was used. SMD simulations were performed at 310 K using the Nosé–Hoover thermostat and semi-isotropic Berendsen pressure coupling at 1 bar.

Configurations for umbrella sampling [58] were extracted along the SMD-derived reaction coordinate at intervals of approximately 0.1 nm. A total of 30 windows were used for outward transport and 40 windows for inward transport. Each umbrella window was first equilibrated for 1 ns, followed by 10 ns of production sampling under a stationary harmonic restraint with a force constant of 3000 kJ $mol^{-1}$ $nm^{-2}$. During umbrella sampling, temperature and pressure were maintained at 310 K and 1 bar using the velocity-rescaling thermostat and semi-isotropic C-rescale barostat, respectively.

The potential of mean force (PMF) profiles were reconstructed using the weighted histogram analysis method (WHAM) [59] implemented in GROMACS, with free energies reported in kcal $mol^{-1}$. For graphical comparison among different transporter–ligand systems, the reconstructed profiles were subsequently translated along the reaction-coordinate and free-energy axes without altering the relative free-energy differences within each profile. The dominant free-energy feature was used as the reference point: the principal minimum was assigned to (0, 0) for well-dominated profiles, whereas the principal maximum was used for barrier-dominated profiles (Figure 2).

## 2.4 Structural and Dynamical Analyses

Protein backbone root-mean-square deviation (RMSD), residue-wise Cα root-mean-square fluctuation (RMSF), and ligand heavy-atom RMSD were calculated from the 100 ns unbiased molecular dynamics trajectories using standard GROMACS analysis procedures [51]. Before calculation, periodic-boundary discontinuities were removed and each trajectory frame was least-squares fitted to the corresponding equilibrated starting structure using the protein backbone. Protein backbone RMSD was calculated from the N, Cα and C backbone atoms and describes the time-dependent global structural deviation of the transporter from its initial equilibrated conformation. Residue-wise Cα RMSF was calculated from the fluctuation of each Cα atom around its time-averaged position in the aligned trajectory and was used to characterise local protein flexibility. Ligand heavy-atom RMSD was calculated using all non-hydrogen ligand atoms after alignment of the transporter backbone to the reference structure; it therefore reflects the combined positional and conformational deviation of the ligand within the transporter rather than intramolecular deformation alone.

To characterise overall protein structural stability, local conformational flexibility, and ligand positional and conformational fluctuations within the transporter, protein backbone RMSD, residue-wise Cα RMSF, and ligand heavy-atom RMSD were calculated from the 100 ns unbiased MD trajectories, respectively. These analyses showed that all twelve systems retained stable transporter frameworks without global structural collapse or unrestricted ligand drift, with GluB10 and FruB10 accommodated through localised, state-dependent adjustments, while outward-facing GLUT5–B12 showed a comparatively larger structural perturbation.

Detailed protein backbone RMSD, ligand heavy-atom RMSD, and Cα RMSF results are provided in the Supporting Information (Figures S1–S3).

Having established the stability of the unbiased ensembles, conformational changes associated with ligand translocation were subsequently characterised from the SMD trajectories using PLUMED 2 [60]. A dual-reference RMSD analysis was employed to monitor the progression of the transporter between its outward- and inward-facing conformational states. For each trajectory frame, RMSDs relative to both conformational references were calculated after optimal structural alignment. Only Cα atoms common to the corresponding inward- and outward-facing reference structures and arranged in identical atom order were included. The resulting reference sets comprised 443 common Cα atoms for GLUT1 and 502 common Cα atoms for GLUT5.

Transporter opening and closure were additionally quantified using distance- and angle-based gating descriptors defined independently for the extracellular and intracellular sides. For GLUT1, two approximately orthogonal gate distances were defined on each side of the transporter. Gate 1 represented the separation between opposing transmembrane-helical segments forming the narrowest region of the opening, whereas Gate 2 described a second, approximately perpendicular separation across the same vestibular region. Each helical segment was represented by the centre of a selected group of Cα atoms. Two complementary gate angles were defined on each side using Cα positions located along the corresponding opposing helices, thereby describing changes in their relative orientations.

To maintain equivalent geometrical definitions between GLUT1 and GLUT5, the validated GLUT1 gating sites were mapped onto homologous GLUT5 positions by sequence alignment followed by structural superposition. Corresponding Cα groups were then used to construct the GLUT5 extracellular and intracellular gate distances and angles, preserving the same overall gating geometry used for GLUT1. The mapped definitions were subsequently applied uniformly to the GLUT5 SMD trajectories together with the dual-reference RMSD analysis.

Together, the dual-reference RMSDs, gate distances, and gate angles were used to characterise transporter conformational changes accompanying ligand translocation.

## 2.5 Dynamic Cross-Correlation Matrix and Community Network Analyses

The following section defines the dynamic cross-correlation matrix (DCCM) [61] and describes its subsequent use in community network analysis (CNA). Correlated residue motions were characterised from the fitted unbiased MD trajectories using a custom Python workflow based on MDAnalysis [62] and NetworkX [63]. Protein residues were represented by their Cα atoms. For residues i and j, the dynamic cross-correlation coefficient was calculated as

$$C_{i,j} = \frac{\left\langle \Delta r_i \cdot \Delta r_j \right\rangle}{\sqrt{\left\langle \left| \Delta r_i \right|^2 \right\rangle \left\langle \left| \Delta r_j \right|^2 \right\rangle}} \quad (1)$$

where $\Delta r_i = r_i - <r_i>$ represents the positional fluctuation of the Cα atom of residue i relative to its time-averaged position. $C_{ij}$ ranges from −1 to 1, with positive and negative values indicating correlated and anticorrelated motions, respectively.

Ligand-coupled dynamics were characterised using the geometric centre of the ligand heavy atoms. Its positional fluctuations were correlated with those of each protein Cα atom according to

$$C_{L,j} = \frac{\left\langle \Delta r_L \cdot \Delta r_i \right\rangle}{\sqrt{\left\langle \left| \Delta r_L \right|^2 \right\rangle \left\langle \left| \Delta r_i \right|^2 \right\rangle}} \quad (2)$$

where $\Delta r_L$ denotes the fluctuation of the ligand heavy-atom geometric centre. The resulting $C_{L,i}$ values were plotted against residue number to generate a one-dimensional ligand–residue dynamic correlation profile, enabling sequence regions dynamically coupled to ligand motion to be identified. The term $C_{L,i}$ will be cited as C(LIG, residue) in Figures 4, 5, and S7-S16 in supporting formation.

Community network analysis (CNA) [64, 65] was subsequently performed by integrating residue–residue dynamic correlations with persistent structural contacts. Each protein residue was treated as a network node. Two residues were connected when any pair of their heavy atoms approached within 4.5 Å in at least 70% of the analysed trajectory frames. For each accepted pair, the edge weight was defined as

$$W_{i,j} = P_{ij}^{contact} \left| C_{i,j} \right| \quad (3)$$

where $P_{ij}^{\text{contact}}$ is the fraction of trajectory frames satisfying the contact criterion and $|C_{ij}|$ represents the magnitude of the corresponding dynamic correlation. Residues were partitioned into dynamically connected communities using greedy modularity maximisation implemented in NetworkX, with a resolution parameter of 1.0. The resulting community assignments were subsequently mapped onto the three-dimensional transporter structures to relate correlated residue networks to the spatial organisation of GLUT1 and GLUT5.

## 2.6 Molecular Mechanics/Generalised Born Surface Area and Residue-wise Binding Interaction Analyses

Protein–ligand interaction energetics were evaluated using the molecular mechanics/generalised Born surface area (MM/GBSA) approach [66] implemented in

gmx_MMPBSA [67]. A total of 100 ns from each unbiased MD trajectory were included in the calculations. The generalised Born model was employed with igb = 5 and an ionic strength of 0.15 M. The MM/GBSA energy was expressed as the sum of the van der Waals, electrostatic, polar solvation, and nonpolar solvation contributions:

$$\Delta G_{MM/GBSA} = \Delta E_{vdw} + \Delta E_{ele} + \Delta G_{GB} + \Delta G_{SA} \qquad (4)$$

where $\Delta E_{\mathrm{vdW}}$, $\Delta E_{\mathrm{ele}}$, $\Delta G_{\mathrm{GB}}$, and $\Delta G_{\mathrm{SA}}$ correspond to the VDWAALS, EEL, EGB, and ESURF terms reported by gmx_MMPBSA, respectively. No entropic correction was included in the present calculations. Accordingly, the calculated values were interpreted as relative effective binding energies rather than absolute binding free energies.

Binding interaction analysis was further performed to characterise residue-level protein–ligand interactions along the unbiased trajectories. Representative residues were selected by considering their interaction contributions together with established substrate-recognition residues of GLUT1 and GLUT5. More negative binding interaction values indicate more favourable ligand–residue interactions. Representative ligand–residue interaction maps were additionally generated to illustrate the local binding environment, following a similar residue-level analysis and visualization strategy reported previously [68].

## 2.7 Chameleonic Conformational Analysis of the B10 Conjugates

The conformational adaptability of GluB10 and FruB10 was characterised using a conjugate-specific framework adapted from the chameleonic efficiency (CE) concept reported previously [39]. Three internal descriptors were employed to characterise the relative arrangement of the sugar and boron-cluster moieties: an intramolecular extension distance ($d_{\mathrm{B10}}$), a global pseudo-dihedral angle ($\varphi_{\mathrm{B10}}$), and a linker dihedral angle ($\lambda_{\mathrm{B10}}$).

The extension coordinate $d_{\mathrm{B10}}$ was defined as the distance between the mass-weighted centres of the sugar and boron-cluster heavy-atom groups. For GLUT1–GluB10, the sugar group comprised C4–C9 and O1–O6, whereas the cluster group comprised B1–B10, C1, and C2. For GLUT5–FruB10, the corresponding groups comprised C1–C6 and O1–O6 for the sugar moiety and B1–B10, C7, and C9 for the cluster moiety. The linker dihedral $\lambda_{\mathrm{B10}}$ was defined as C9–O6–C3–C1 for GLUT1–GluB10 and C1–O1–C8–C7 for GLUT5–FruB10.

Global compact-to-extended rearrangement was further described using the pseudo-dihedral $\varphi_{\mathrm{B10}}$, defined by the mass-weighted centre of the sugar core, the linker oxygen, the linker carbon, and the mass-weighted centre of the boron-cluster moiety. For GLUT1–GluB10, the four defining points were the mass-weighted centre of C4–C9/O1–O5, O6, C3, and the mass-weighted centre of B1–B10/C1/C2, respectively. For GLUT5–FruB10, the corresponding definition used the mass-weighted centre of C1–C6/O2–O6, O1, C8, and the mass-weighted centre of B1–B10/C7/C9. The absolute value of $\varphi_{\mathrm{B10}}$ was used to classify B10-conjugate conformations as compact ($|\varphi_{\mathrm{B10}}| < 120°$), intermediate ($120° \leq |\varphi_{\mathrm{B10}}| < 150°$), or extended ($|\varphi_{\mathrm{B10}}| \geq 150°$).

Productive-like conformations were defined by a linker orientation satisfying $120° \leq \lambda_{\mathrm{B10}} \leq 240°$. Ligand coordinates were reconstructed across periodic boundaries before evaluation of the intramolecular conformational descriptors. Conformational populations were evaluated from the 100 ns unbiased MD trajectories, comprising 1001 frames for each B10-conjugate system. The fractions of productive compact ($P_{\mathrm{C}}$), productive intermediate ($P_{\mathrm{I}}$), and productive extended ($P_{\mathrm{E}}$) conformations were determined separately. The intermediate population was retained for conformational description but was excluded from the CE-like calculation.

To quantify the ability of each B10 conjugate to access both productive compact and productive extended conformations, a balance term was defined as

$$B = 1 - \frac{\left|P_C - P_E\right|}{P_C + P_E} \qquad (5)$$

and the B10-conjugate chameleonic-efficiency-like metric was calculated as

$$CE_{like} = B\left(P_C + P_E\right) \qquad (6)$$

where higher CE-like values indicate both a larger overall population of productive terminal conformations and a more balanced distribution between compact and extended states. When $P_{\mathrm{C}} + P_{\mathrm{E}} = 0$, both B and $\mathrm{CE}_{\mathrm{like}}$ were assigned a value of zero.

# 3. Results and Discussion

## 3.1 Translocation free-energy profiles

Potential-of-mean-force calculations were used as the primary thermodynamic comparison of ligand translocation through GLUT1 and GLUT5 (Figure 2). Previous studies of GLUT-mediated sugar transport have shown that movement along the permeation pathway is accompanied by pronounced position-dependent changes in free energy, with local minima corresponding to energetically favourable regions sampled during transport [26, 69]. Conversely, elevated regions of a PMF represent energetic penalties along the pathway, to which loss of favourable solute–water interactions can contribute when dehydration is not sufficiently compensated by interactions with the surrounding protein [70]. PMF was therefore used here to compare translocation energetics rather than as a direct measure of equilibrium binding affinity.

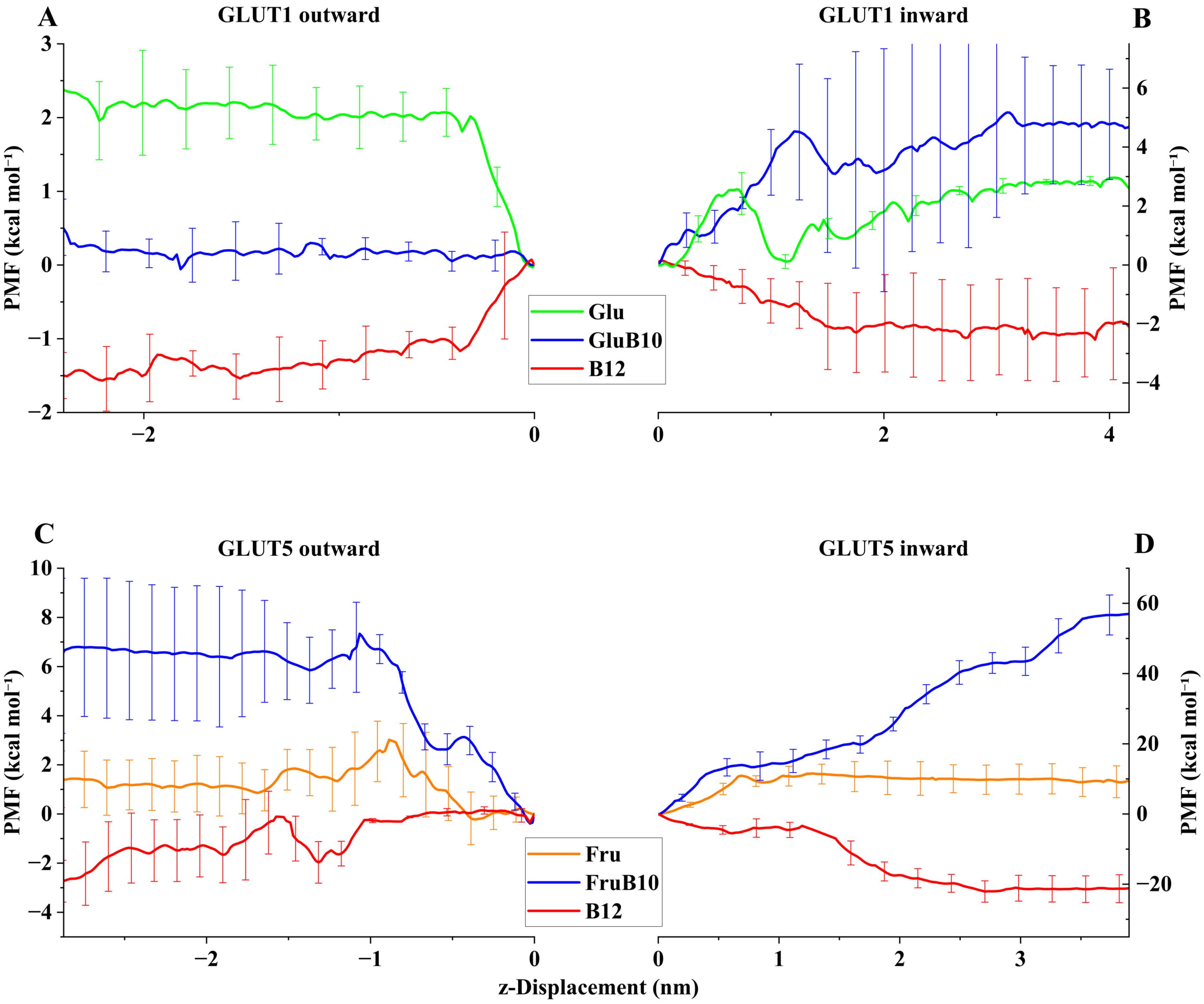

**Figure 2. Potential-of-mean-force profiles for ligand translocation through GLUT1 and GLUT5 in outward- and inward-directed pathways. Natural substrates, the corresponding sugar conjugates (GluB10 or FruB10), and B12 are compared within each transporter/state.**

A consistent difference between the boron-containing systems was observed across the four transport pathways for each protein. GluB10 and FruB10 showed more favourable PMF characteristics than the corresponding B12 systems in both outward- and inward-directed transport through GLUT1 and GLUT5. This cross-transporter and cross-direction ordering constitutes the principal energetic evidence for the GLUT-mediated Trojan effect [21, 24].

The comparison with the natural substrates revealed a distinct feature specific to the GLUT5–FruB10 system: FruB10 displayed more favourable PMF behaviour than D-fructose in both transport directions. We here define this GLUT5–FruB10-specific energetic enhancement as the chameleon effect [39]. The term is used to describe the unusual ability of FruB10 to achieve a more favourable translocation free-energy profile than the native GLUT5 substrate, with its molecular origin examined below in the context of environment-dependent conformational adaptation [39]. The conformational contribution to this chameleon effect was further quantified using the CE-like metric, as described in Sections 2.7 and 3.3.

The PMF analysis therefore identifies two related but distinct energetic features: the **Trojan effect**, in which sugar conjugation enables the boron-containing cargo to access a more favourable GLUT-mediated translocation pathway than B12, and the GLUT5–FruB10-specific **chameleon effect**, which provides an additional energetic advantage over D-fructose itself. These two PMF-defined behaviours provide the energetic framework for the analyses below.

## 3.2 Binding Interaction

**MM/GBSA energetics.** To explore whether the PMF-defined Trojan effect and the GLUT5–FruB10-specific chameleon effect were accompanied by corresponding differences in bound-state energetics, molecular mechanics/generalised Born surface area (MM/GBSA) calculations [66, 67] were performed using the interaction and solvation components extracted from the unbiased trajectories. The analysis therefore focused on the same energetic contrasts highlighted by the PMF results (Table 1).

**Table 1. Summary of MM/GBSA energy components from long unbiased MD simulations (kcal $mol^{-1}$).**

| **System** | $\Delta E_{\mathrm{vdw}}$ | $\Delta E_{\mathrm{ele}}$ | $\Delta G_{\mathrm{GB}}$ | $\Delta G_{\mathrm{SA}}$ | $\Delta G_{\mathrm{total}}$ |
| --- | --- | --- | --- | --- | --- |
| **GLUT1–Glucose (outward)** | **-15.29 ± 2.08** | **-9.65 ± 5.03** | **18.67 ± 4.04** | **-2.76 ± 0.29** | **-9.03 ± 2.52** |
| **GLUT1–Glucose (inward)** | **-16.55 ± 2.40** | **-13.03 ± 4.30** | **22.39 ± 2.10** | **-3.11 ± 0.23** | **-10.31 ± 2.65** |
| **GLUT1–GluB10 (outward)** | **-19.52 ± 1.44** | **-3.68 ± 4.35** | **20.73 ± 4.13** | **-2.95 ± 0.41** | **-5.42 ± 1.16** |
| **GLUT1–GluB10 (inward)** | **-24.01 ± 1.33** | **-2.49 ± 5.98** | **22.00 ± 5.68** | **-3.75 ± 0.32** | **-8.25 ± 0.72** |
| **GLUT1–B12 (outward)** | **-12.37 ± 3.41** | **-118.96 ± 33.32** | **157.26 ± 32.20** | **-1.76 ± 0.34** | **24.17 ± 6.19** |
| **GLUT1–B12 (inward)** | **-10.50 ± 1.22** | **-143.87 ± 21.05** | **180.67 ± 22.76** | **-1.09 ± 0.19** | **25.21 ± 3.79** |
| **GLUT5–Fructose (outward)** | **-16.63 ± 1.96** | **-11.94 ± 6.08** | **23.62 ± 4.41** | **-3.02 ± 0.28** | **-7.97 ± 2.94** |
| **GLUT5–Fructose (inward)** | **-20.96 ± 1.70** | **-15.45 ± 5.51** | **27.65 ± 3.73** | **-3.59 ± 0.17** | **-12.35 ± 2.85** |
| **GLUT5–FruB10 (outward)** | **-30.26 ± 2.89** | **-15.71 ± 6.83** | **29.09 ± 4.52** | **-5.12 ± 0.42** | **-22.00 ± 4.75** |
| **GLUT5–FruB10 (inward)** | **-31.47 ± 2.36** | **-11.64 ± 5.42** | **24.11 ± 2.76** | **-5.49 ± 0.27** | **-24.48 ± 3.56** |
| **GLUT5–B12 (outward)** | **-18.65 ± 2.76** | **-109.43 ± 20.07** | **161.79 ± 24.09** | **-2.62 ± 0.26** | **31.09 ± 5.04** |
| **GLUT5–B12 (inward)** | **-14.39 ± 2.21** | **-116.98 ± 18.18** | **163.23 ± 15.88** | **-2.49 ± 0.13** | **29.37 ± 5.07** |

**Values are reported as mean ± SD over the available trajectory frames for each system.** $\Delta G_{\mathrm{total}} = \Delta E_{\mathrm{vdw}} + \Delta E_{\mathrm{ele}} + \Delta G_{\mathrm{GB}} + \Delta G_{\mathrm{SA}}$.

For the Trojan effect, the clearest energetic distinction was observed between the sugar-conjugated B10 systems and the B12 controls. The B10 conjugates retained substantial favourable direct interactions with the transporters, whereas the dianionic B12 systems displayed a markedly different balance: strong favourable electrostatic interactions were accompanied by a large positive generalised-Born contribution, corresponding to a polar-solvation penalty of approximately 157–181 kcal $mol^{-1}$ across the four B12 systems. Large individual MM/GBSA components should therefore be interpreted through their compensation in the total energy rather than from their absolute magnitudes alone. Geng et al. reported $\Delta G_{GB}$ contributions of 183.40–300.90 kcal $mol^{-1}$ that were largely offset by $\Delta E_{ele}$ contributions of −304.28 to −171.57 kcal $mol^{-1}$, yielding total binding energies of substantially smaller magnitude whose relative ranking was consistent with experimental dissociation constants [71]. Consequently, the strong electrostatic attraction of B12 did not translate into favourable total endpoint energetics. This trend is consistent with the less favourable PMF profiles of B12, although MM/GBSA and PMF describe different thermodynamic quantities and should not be interpreted interchangeably. The overall energetic trend was again qualitatively consistent with the experimentally observed GLUT1-targeted Trojan-horse behaviour reported by Matović and co-workers [21, 24], whereas the GLUT5 results provided the corresponding prospective comparison.

The comparison with the natural substrates further highlighted the GLUT5–FruB10-specific chameleon effect. In GLUT1, GluB10 showed less favourable total MM/GBSA energetics than D-glucose in both conformational states, despite retaining a substantial favourable van der Waals contribution. In GLUT5, however, FruB10 showed stronger favourable van der Waals interactions without a comparable increase in the generalised-Born solvation penalty, resulting in more favourable total MM/GBSA energetics than D-fructose in both conformational states. This GLUT5–FruB10-specific energetic advantage directly parallels the chameleon effect defined from the PMF profiles, providing an energetic counterpart to the same abnormal enhancement observed during translocation.

**Residue-wise Interaction.** Binding interaction analysis further characterised the local atomic environments of the ligands and showed extensive overlap with experimentally established GLUT1 and GLUT5 recognition sites (Figure 3 and Figures S4–S6) [34, 72].

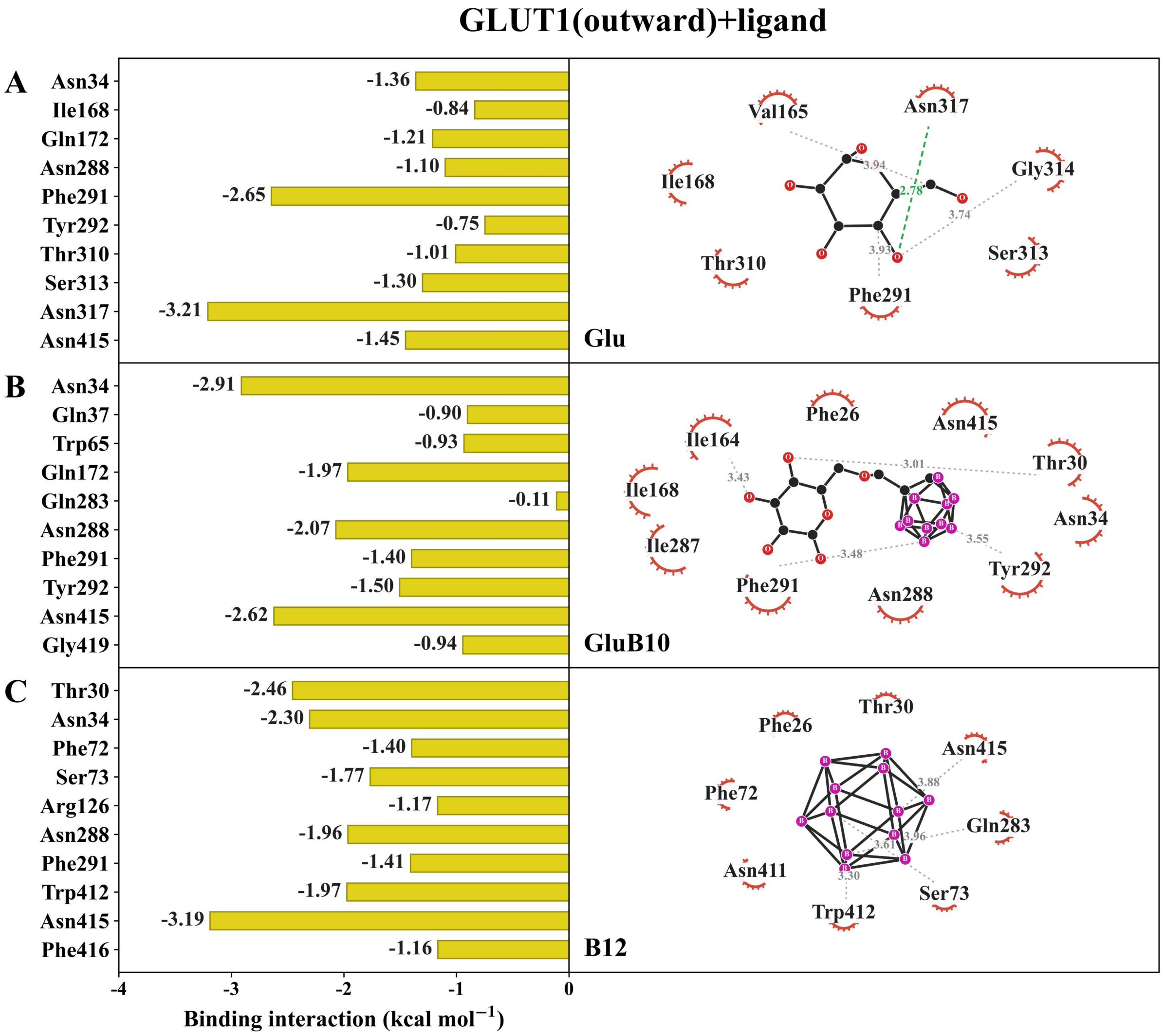

**Figure 3. Binding interaction analysis of representative outward-state GLUT1 systems. (A) GLUT1–D-glucose, (B) GLUT1–GluB10, and (C) GLUT1–B12. Each panel presents the ten residues with the most favorable mean binding interaction values calculated from unbiased trajectories (left) and a representative ligand–residue interaction map of the binding pocket (right). More negative binding interaction values indicate stronger favorable interactions between residues and ligands. The interaction profiles reveal differences in residue-level recognition patterns among the three ligands, with GluB10 showing a profile comparable to the native substrate while B12 exhibits a distinct interaction pattern.**

Across the outward- and inward-facing GLUT1 systems, residues appearing around D-glucose and/or GluB10 included Gln282, Gln283, Asn288, Asn317 and Asn415, which belong to the experimentally established sugar-recognition region, together with Asn34, Tyr292 and Thr310 in the extracellular-gating region and Glu380 and Trp388 within the central cavity [72]. In particular, outward-facing GluB10 retained Gln283, Asn288 and Asn415 together with Asn34 and Tyr292, whereas the inward-facing system recovered Gln282, Gln283, Glu380, Trp388 and Asn415. Thus, addition of the boron-containing moiety did not displace GluB10 from the experimentally characterised GLUT1 substrate environment, but was accommodated within the same local region used for monosaccharide recognition. B12 also contacted several residues in this region, although its surrounding residue pattern differed from those of D-glucose and GluB10.

The GLUT5 systems showed an equally clear correspondence with the experimentally characterised fructose-binding site. Across the FruB10 outward- and inward-facing interaction maps, the local environment included Tyr31, Gln166, Ile169, Ile173, Gln287, Gln288, Asn324, His386, Ser391 and Trp419 (Figures S5 and S6). These residues closely match the central fructose-binding region defined by the GLUT5 crystal structures and mutational measurements, in which Gln166, Ile169, Ile173, Gln287, Gln288, Asn324 and Trp419 line the central cavity, while mutations involving Tyr31, His386 and Ser391 markedly affect fructose binding [34]. The repeated appearance of these experimentally implicated residues around FruB10 in both conformational states therefore indicates that the conjugate remains compatible with the native GLUT5 fructose-recognition environment despite incorporation of the boron-containing group. The corresponding B12 and natural-substrate maps are provided in the Supporting Information for comparison.

Taken together, the principal value of the binding interaction analysis lies in the structural correspondence between the simulated ligand environments and experimentally established monosaccharide-recognition sites [34, 72]. GluB10 preserves extensive contact with the GLUT1 sugar-recognition region, providing atomistic support for retention of transporter recognition in the experimentally motivated Trojan horse strategy [21, 24]. FruB10 similarly occupies an environment strongly overlapping with the native GLUT5 fructose-binding site in both conformational states, supporting its predicted compatibility with GLUT5 and providing structural context for the favourable PMF and MM/GBSA trends described above.

**Dynamic correlation and community organisation.** DCCM and community-network analyses [61, 64] were used to determine how these local conformational responses were embedded in the broader collective dynamics of the transporters (Figures 4 and 5; Figures S7–S16). Correlated and anticorrelated motions were interpreted as different components of collective protein motion rather than as intrinsically favourable and unfavourable behaviour [64]. The community analysis likewise was not interpreted on the basis of community number alone; instead, the continuity of the network, the distribution of inter-community coupling, and the ligand–residue correlation profiles were considered together [61]. It should be noted that DCCM–CNA describes dynamic organisation and does not establish a causal relationship between a particular community and the PMF.

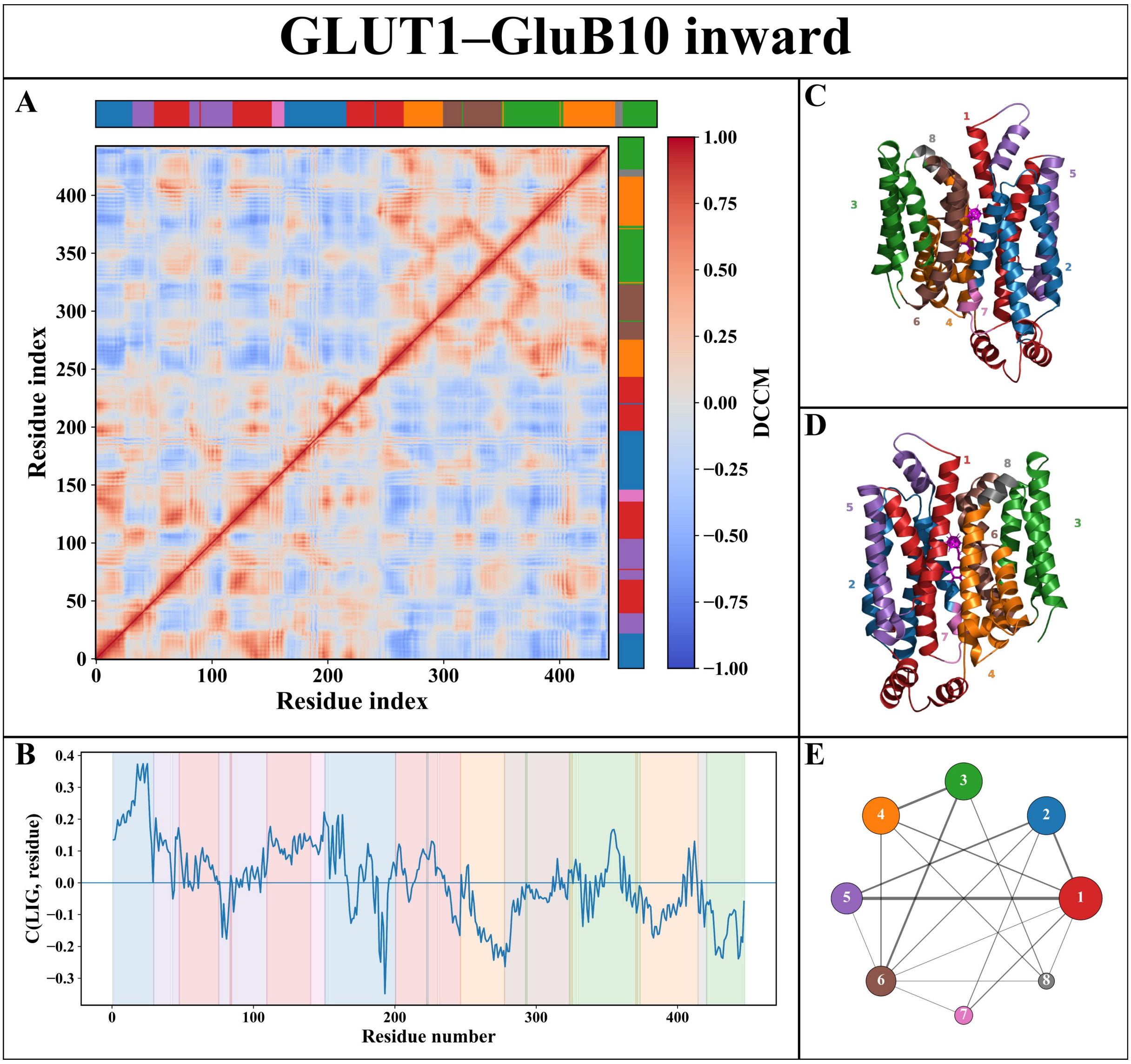

**Figure 4. Dynamic cross-correlation matrix (DCCM) and community network analysis (CNA) of the inward-facing GLUT1–GluB10 system. (A) Residue–residue DCCM, in which red and blue indicate positively and negatively correlated motions, respectively; the coloured strips along the upper and right margins indicate residue-community assignments. (B) Ligand–residue dynamic correlation profile, calculated between fluctuations of the ligand heavy-atom geometric centre and each protein Cα atom; the shaded residue intervals indicate community membership. (C, D) Two complementary structural views of GLUT1 coloured according to the same community assignments, with numerical labels identifying communities 1–8. (E) CNA graph, in which each numbered node represents one community, node size reflects community size, and edge width indicates relative intercommunity connectivity. Community colours are categorical and strictly conserved across all panels: each colour identifies the same residue community in the annotation strips in (A), shaded intervals in (B), structural regions in (C, D), and nodes in (E). These categorical community colours are independent of the continuous red–white–blue DCCM scale in (A).**

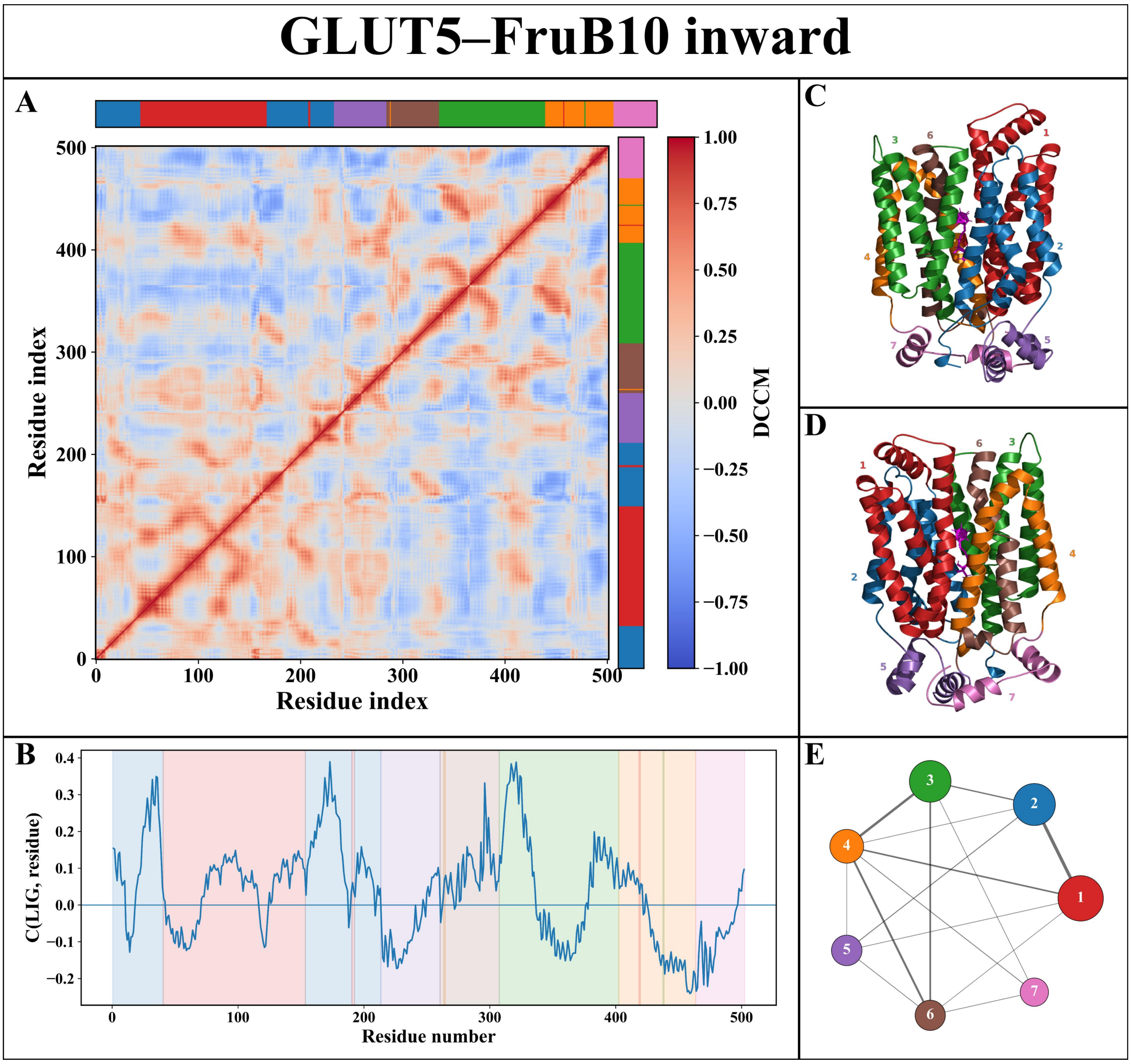

**Figure 5. Dynamic cross-correlation matrix (DCCM) and community network analysis (CNA) of the inward-facing GLUT5–FruB10 system. (A) Residue–residue DCCM, in which red and blue indicate positively and negatively correlated motions, respectively; the coloured strips along the upper and right margins indicate residue-community assignments. (B) Ligand–residue dynamic correlation profile, calculated between fluctuations of the ligand heavy-atom geometric centre and each protein Cα atom; the shaded residue intervals indicate community membership. (C, D) Two complementary structural views of GLUT5 coloured according to the same community assignments, with numerical labels identifying communities 1–7. (E) CNA graph, in which each numbered node represents one community, node size reflects community size, and edge width indicates relative intercommunity connectivity. Community colours are categorical and strictly conserved across all panels: each colour identifies the same residue community in the annotation strips in (A), shaded intervals in (B), structural regions in (C, D), and nodes in (E). These categorical community colours are independent of the continuous red–white–blue DCCM scale in (A).**

For the inward-facing GLUT1 systems, GluB10 broadly retained the D-glucose-like pattern of correlated and anticorrelated motions while producing a local redistribution of coupling between residue communities (compare Figure S8 with Figure 4). In these plots, preservation of the principal positive and negative blocks in panel A and of the corresponding ligand-coupled residue intervals in panel B indicates retention of the overall dynamical pattern, whereas changes in the number and strength of intercommunity connections in panel E indicate local redistribution. Panels C and D map the affected communities onto the three-dimensional transporter structure.

A related but more pronounced reorganisation was observed for inward-facing GLUT5–FruB10 (compare Figure S13 with Figure 5). The corresponding DCCM heatmap and ligand–residue correlation profile (panels A and B, respectively) show that the principal dynamically coupled regions of the D-fructose system were retained, but were redistributed into more clearly separated correlated and anticorrelated segments. The altered connectivity of the community network in panel E further indicates reorganisation of communication between these regions, while panels C and D locate the affected communities within the transmembrane architecture.

Accordingly, the Binding Interaction maps (Figures S5 and S6 in Supporting Information) provide the residue-level counterpart to the collective reorganisation detected by DCCM and community network analysis, showing that FruB10 preserved Thr170, Ile173 and Gln177 on transmembrane helix 5 (TM5); Val292, Tyr296 and Tyr303 within the split TM7 region; Thr317, Thr320, Gly321 and Asn324 on TM8; and Val383 and His386 on TM10. Conversely, the D-fructose-associated contacts involving Leu174 on TM5, Asn293 and Ile295 on TM7b, and Ala318 on TM8 were not retained in the FruB10 contact set. FruB10 instead recruited Tyr31, Val35, Ala36 and Asn39 on TM1; Gln166 and Ile169 on TM5; Gln288 and Ala299 on TM7; and Val379 and Ser391 on TM10. The Binding Interaction maps display the dominant energetic subset of this contact reorganisation: residue labels shared by the D-fructose and FruB10 panels indicate retained interactions, whereas system-specific labels indicate contacts that were lost or newly recruited following B10 conjugation.

Thus, FruB10 did not establish an entirely new interaction site, but retained the central fructose-recognition framework while redistributing contacts towards TM1 and the TM7–TM10 gating region. The involvement of Gln166, Gln288, Tyr296, Asn324, His386 and Ser391 is consistent with the experimentally and computationally characterised coupling of fructose recognition to TM7b and TM10 rearrangement in GLUT5 [34, 36].

By contrast, the inward-facing B12 complexes exhibited pronounced but less coherently organised responses (Figures S11 and S16). Depending on the transporter, panels A and B show that the correlated motions were either confined to a few localised residue pathways or distributed diffusely across the protein, while panel E lacks the comparably organised intercommunity connectivity observed for the B10 conjugates. Panels C and D identify the structural locations of these affected communities. The combined analyses therefore distinguish the retention and controlled redistribution of substrate-like collective dynamics by the B10 conjugates from the more heterogeneous responses induced by B12. These correlations provide a dynamical context for the potential of mean force and energetic results, but do not by themselves establish the energetic origin of those differences.

The natural substrates provided state-specific reference patterns for both transporters. In outward-facing GLUT1, D-glucose formed a connected community organisation with a prominent ligand-correlated region in the central portion of the protein (Figure S7). GluB10 retained the principal cross-region network while redistributing the correlated motions into a more differentiated community pattern (Figure S9). B12 remained dynamically coupled to the protein but exhibited more intermittent ligand–residue correlations and more frequent changes between positively and negatively correlated regions (Figure S10). In outward-facing GLUT5, D-fructose likewise established a connected dynamic framework (Figure S12). FruB10 preserved substantial elements of this organisation while concentrating a prominent ligand-coupled response around residues 260–320 (Figure S14), whereas B12 produced a broader and less spatially focused correlation profile (Figure S15). Comparison with the inward-facing systems confirmed that the detailed community boundaries and the positions, signs and magnitudes of the ligand–residue correlations were state dependent and therefore differed between the outward- and inward-facing conformations (Figures 4 and 5; Figures S7–S16). These state-dependent differences altered the detailed distribution of the dynamic response but did not change the overall qualitative result: the B10 conjugates retained substantial elements of the organised dynamics observed with the corresponding natural substrates, whereas the B12 responses were more heterogeneous. The complete state-specific dynamic cross-correlation matrices, ligand–residue correlation profiles, structural community assignments and community network analyses are provided in the Supporting Information (Figures S7–S16).

## 3.3 Conformational Dynamics and Quantification of Chameleonic Efficiency (CE)

**Gating and conformational responses.** The conformational responses associated with ligand displacement were examined from the SMD trajectories [57] using dual-reference RMSD [73] together with extracellular and intracellular gate distances and angles (Figures 6–8 and Figures S17–S19).

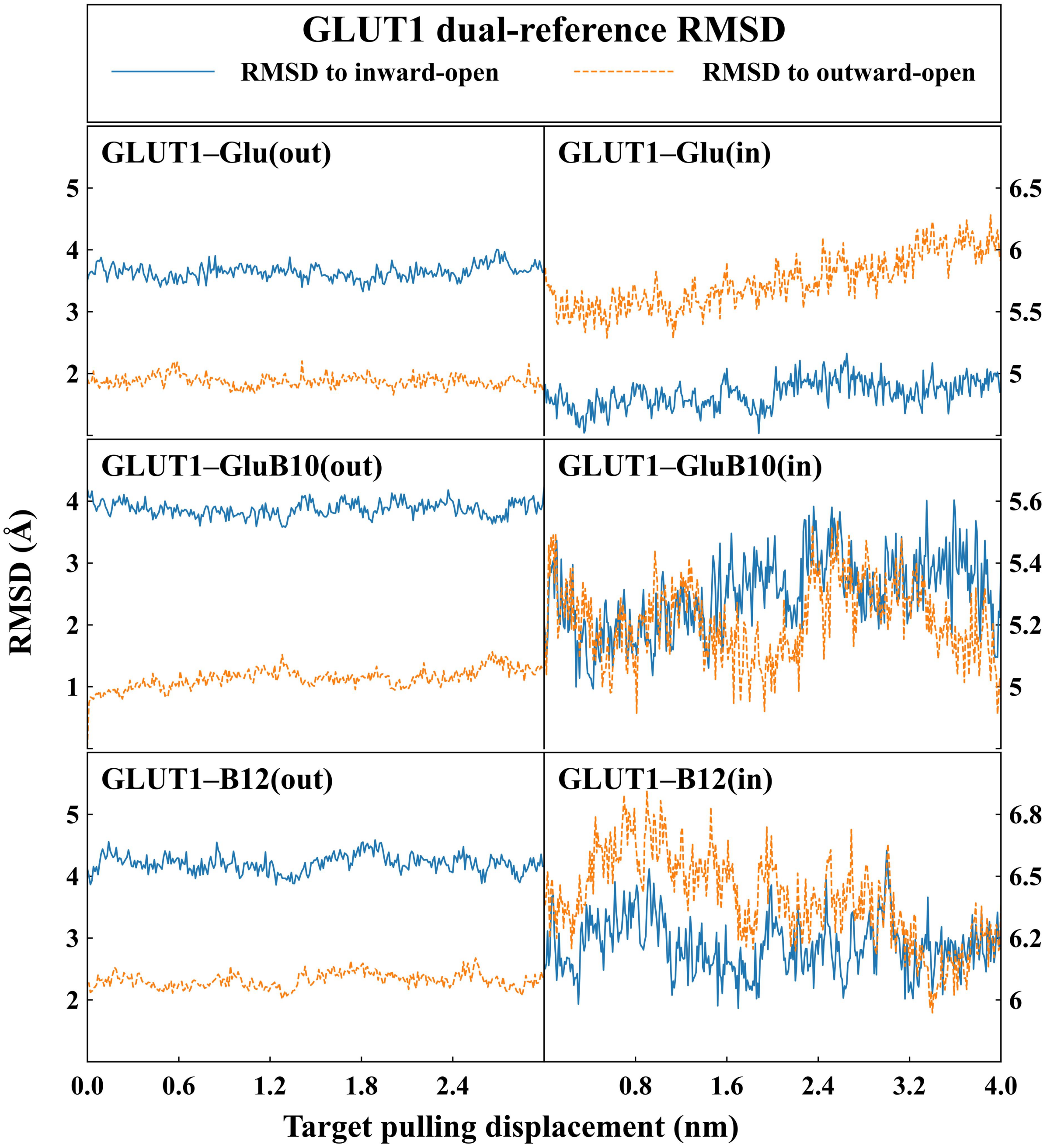

**Figure 6. Dual-reference RMSD profiles of the GLUT1 systems during SMD-driven ligand displacement. Protein Cα RMSDs relative to the inward-open and outward-open structural references are shown in blue and orange, respectively. Rows correspond to D-glucose, GluB10 and B12, while the left and right columns show outward- and inward-directed trajectories, respectively. The horizontal axis represents target pulling displacement rather than simulation time.**

For the dual-reference RMSD analysis, each trajectory frame was compared separately with the corresponding outward-open and inward-open structural references. This use of RMSD against multiple experimentally derived conformational references follows the analytical principle employed by Ke et al. to monitor the progression of GLUT1 and XylE among inward-facing, occluded and outward-facing conformations [73]. A lower RMSD indicates greater structural similarity to the corresponding reference. Comparable RMSDs to the two references indicate only that the sampled structure is similarly distant from them and do not, by themselves, establish that it represents a canonical intermediate state.

Across all outward-directed trajectories, the RMSD to the outward-open reference remained lower than that to the inward-open reference (Figure 6 and Figure S17). For the three GLUT1 systems, the separation between the two RMSD profiles changed relatively little during ligand displacement, although small fluctuations were present (Figure 6). The GLUT5 systems showed more varied responses. GLUT5–D-fructose remained closer to the outward-open reference, whereas GLUT5–FruB10 showed marked displacement-dependent increases in both RMSDs while retaining a lower RMSD to the outward-open reference. The GLUT5–B12 profiles changed mainly during the initial part of the trajectory and subsequently fluctuated within narrower ranges (Figure S17). Thus, none of the outward-directed trajectories showed a reversal from greater similarity to the outward-open reference towards greater similarity to the inward-open reference.

The inward-directed trajectories differed more clearly among the ligands and transporters. GLUT1–D-glucose remained closer to the inward-open reference throughout the trajectory. By contrast, the two RMSD profiles of GLUT1–GluB10 repeatedly overlapped or crossed, showing no sustained difference in similarity to the two reference structures. For GLUT1–B12, the initially separated profiles gradually approached one another near the end of the pulling pathway (Figure 6). In GLUT5, the two D-fructose RMSDs increased markedly during the latter part of the trajectory and remained relatively close to one another, indicating increasing deviation from both reference structures. The GLUT5–FruB10 profiles also repeatedly overlapped and crossed, whereas GLUT5–B12 consistently remained closer to the inward-open reference (Figure S17). The directly shared feature of the two inward-directed B10 systems was therefore the comparable and repeatedly crossing RMSDs to the two references, rather than convergence towards either reference structure.

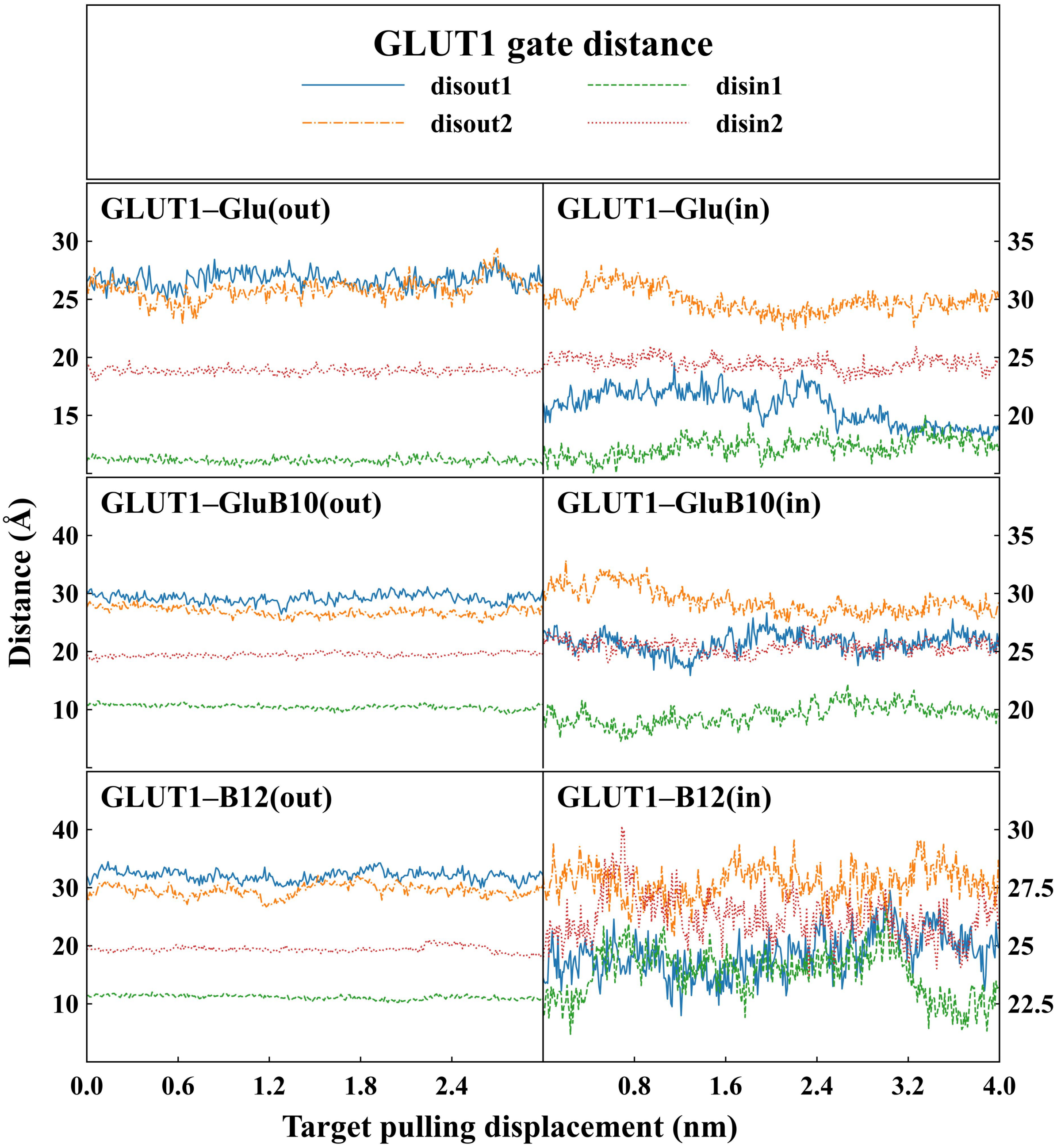

**Figure 7. Gate-distance profiles of the GLUT1 systems during SMD-driven ligand displacement. The two extracellular gate-distance coordinates are denoted disout1 and disout2, and the two intracellular coordinates are denoted disin1 and disin2. Rows correspond to D-glucose, GluB10 and B12, while the left and right columns show outward- and inward-directed trajectories, respectively. Distances are plotted against target pulling displacement.**

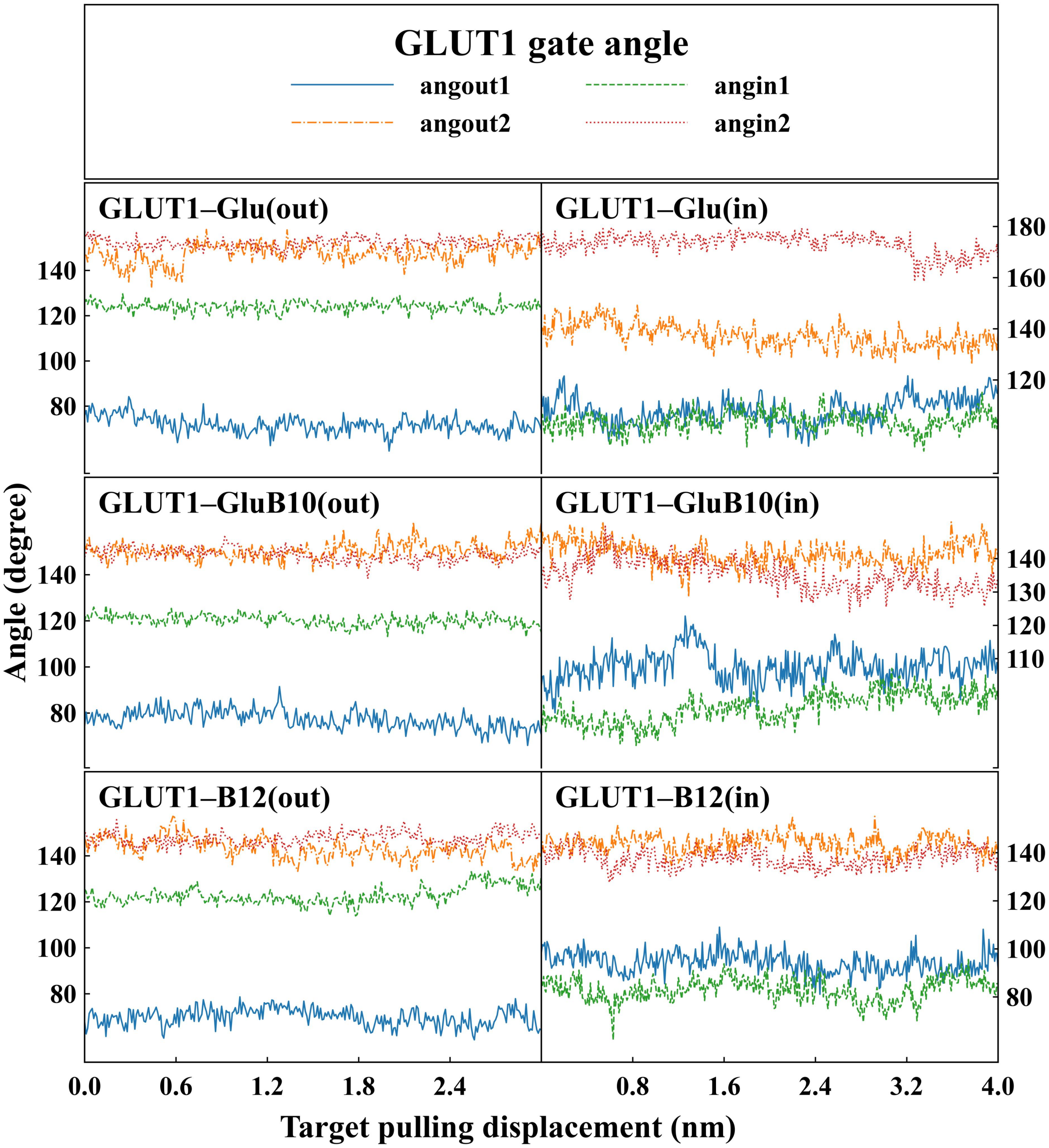

**Figure 8. Gate-angle profiles of the GLUT1 systems during SMD-driven ligand displacement. The two extracellular gate-angle coordinates are denoted angout1 and angout2, and the two intracellular coordinates are denoted angin1 and angin2. Rows correspond to D-glucose, GluB10 and B12, while the left and right columns show outward- and inward-directed trajectories, respectively. Angles are plotted against target pulling displacement.**

The gate-coordinate profiles did not show a uniform response in which outward-directed displacement affected only the extracellular gate or inward-directed displacement affected only the intracellular gate. Instead, the direction and magnitude of the changes depended on the transporter, ligand and individual coordinate (Figures 7 and 8; Figures S18 and S19). During outward-directed displacement, most gate-distance and gate-angle coordinates remained within relatively narrow ranges. For GLUT1–GluB10, the clearest distance variation occurred in disout1, whereas disout2 and the two intracellular-distance coordinates changed comparatively little (Figure 7). GLUT5–FruB10 showed modest decreases followed by partial recovery in the two extracellular-distance coordinates, while its intracellular-distance coordinates remained relatively stable (Figure S18). The outward-directed angle profiles were broadly stable for GLUT1–GluB10. GLUT5–FruB10 showed a more evident variation in angout1, whereas its other angular coordinates changed less markedly (Figure 8 and Figure S19).

During inward-directed displacement, changes occurred in both extracellular and intracellular coordinates. For GLUT1–GluB10, disout2 decreased, while disout1 and disin1 fluctuated and disin2 remained comparatively stable. Among the angular coordinates, the clearest changes occurred in angout1 and angin1, both of which increased during part of the pulling pathway before fluctuating around their altered values (Figures 7 and 8). For GLUT5–FruB10, disout2, disin1 and disin2 varied along the trajectory. Its two intracellular-angle coordinates changed in opposite directions during the latter part of the pathway, with angin1 decreasing and angin2 increasing (Figures S18 and S19). The corresponding native-sugar systems also showed coordinate-dependent changes on both sides of the transporter and therefore did not define a simple one-sided gate response.

The B12 responses were likewise transporter dependent. Inward-directed GLUT1–B12 showed pronounced fluctuations in several gate-distance coordinates, whereas inward-directed GLUT5–B12 exhibited smoother changes in individual distance coordinates. Its angle profiles also changed in different directions at different stages of the trajectory rather than displaying uniformly irregular behaviour (Figures 7 and 8; Figures S18 and S19). Therefore, the gate-coordinate results do not support a single gate-opening or gate-closing sequence shared by all ligands and transporters.

Taken together, the dual-reference RMSD [73] and gate-coordinate results show that displacement of the B10 conjugates was accompanied by transporter- and coordinate-dependent protein adjustments. In both inward-directed B10 systems, the repeatedly overlapping RMSDs to the two structural references occurred together with changes in several extracellular and intracellular gate coordinates (Figures 6–8 and Figures S17–S19). These SMD-derived results describe structural responses along an externally imposed pulling pathway [57] and therefore do not independently demonstrate spontaneous transport or determine energetic favourability. The energetic differences are evaluated primarily from the potential of mean force profiles, while the following analysis examines whether the protein responses were accompanied by conformational adaptation within GluB10 and FruB10 themselves.

**Ligand adaptation and definition of chameleonic efficiency.** The internal conformational behaviour of the B10 conjugates was finally examined using $d_{\mathrm{B10}}$, $\varphi_{\mathrm{B10}}$, and $\lambda_{\mathrm{B10}}$ as defined in section 2.7, together with the CE-like population metric [39] defined from productive compact and productive extended states (Figures 9–11 and Figure S20). Representative conformations confirmed that compact and extended states corresponded to genuine changes in the relative arrangement of the sugar and boron-containing moieties, accompanied by linker rotation while retaining productive-like linker orientations (Figure 9). These observations provide a structural basis for interpreting the population analysis rather than treating the CE-like value as an abstract measure alone.

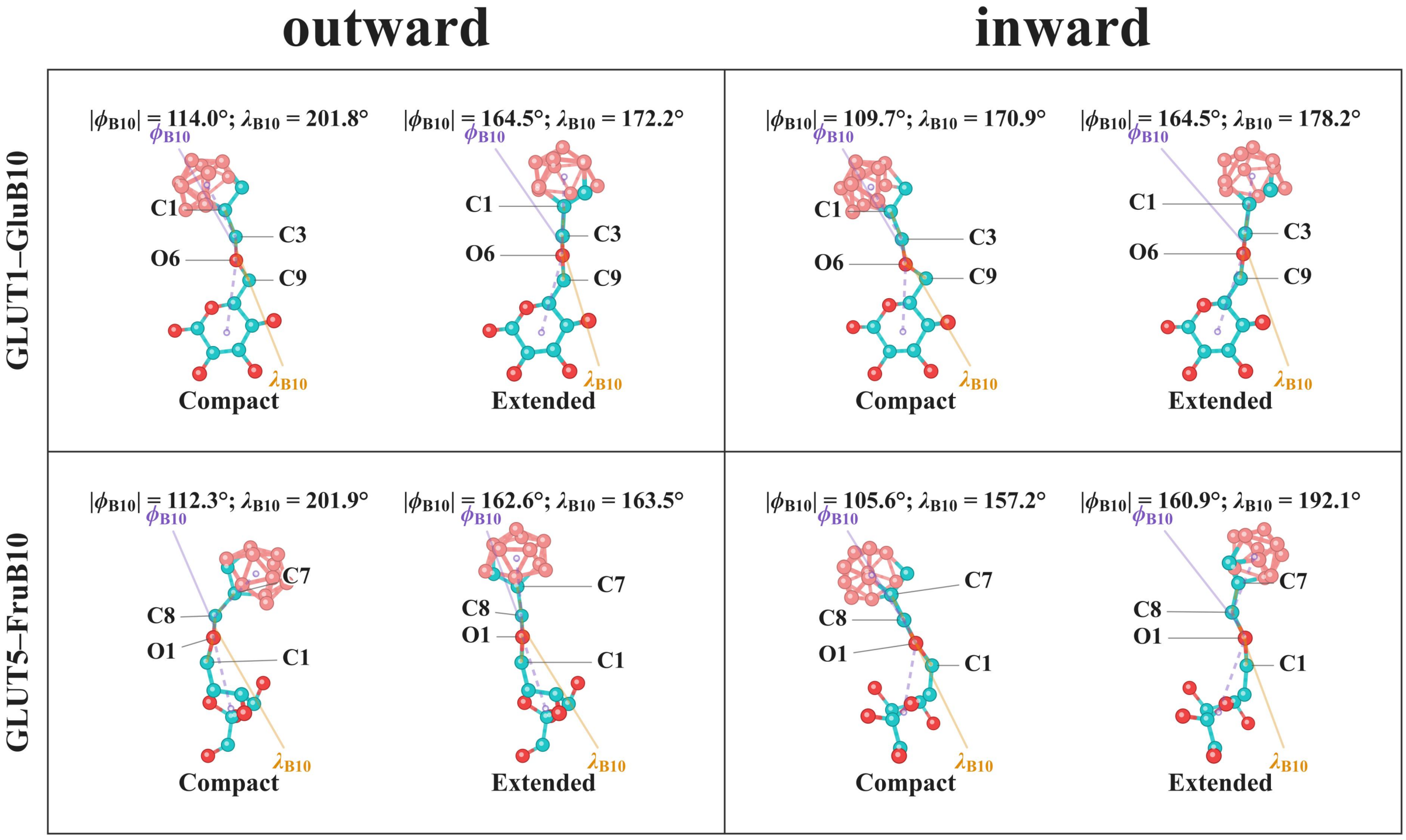

**Figure 9. Representative compact and extended conformations of GluB10 and FruB10 in outward- and inward-facing transporter environments, annotated by the B10-conjugate angular descriptors $|\varphi_{B10}|$ and $\lambda_{B10}$.**

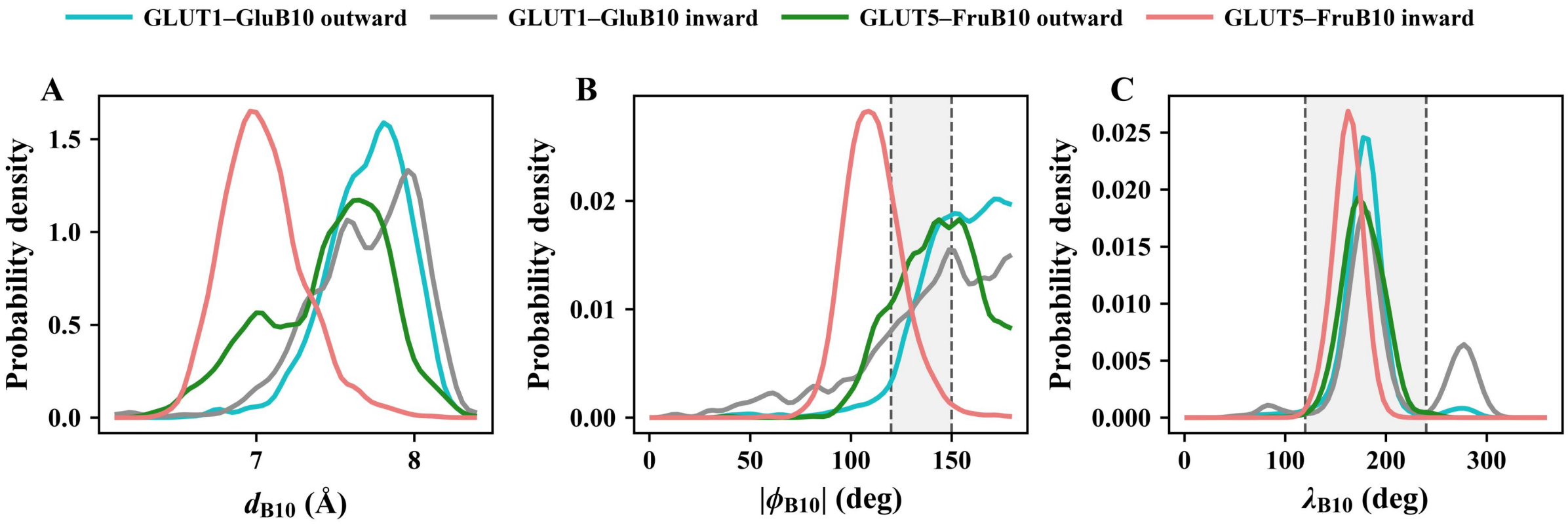

**Figure 10. Conformational distributions of the four B10-conjugate systems. Probability-density distributions are shown for (A) the extension distance $d_{B10}$, (B) the absolute global pseudo-dihedral $|\varphi_{B10}|$, and (C) the linker dihedral $\lambda_{B10}$. Cyan, grey, green and red curves represent outward-facing GLUT1–GluB10, inward-facing GLUT1–GluB10, outward-facing GLUT5–FruB10 and inward-facing GLUT5–FruB10, respectively. In panel B, conformations with $|\varphi_{B10}| < 120°$ were classified as compact, the grey-shaded region between 120° and 150° represents intermediate conformations, and conformations with $|\varphi_{B10}| \geq 150°$ were classified as extended. In panel C, the grey-shaded region bounded by the dashed lines ($120° \leq \lambda_{B10} \leq 240°$) denotes the productive-like linker-orientation window, whereas conformations outside this window were classified as non-productive-like. Productive compact, intermediate and extended populations were assigned by combining the conformational classification in panel B with the productive-like linker criterion in panel C; the productive intermediate population was retained for conformational description but excluded from the CE-like calculation.**

In Figure 10, the four B10-conjugate systems displayed markedly different conformational populations. GluB10 sampled compact and extended conformations in both GLUT1 states, but the productive terminal populations remained comparatively imbalanced. FruB10 showed the clearest state dependence (Figure 11A). In outward-facing GLUT5, FruB10 retained substantial productive populations in both compact and extended states and reached the highest CE-like value among the four B10-conjugate systems, 30.77% (Figure 11B). Upon transition to the inward-facing environment, the population shifted strongly toward the productive compact state, while the extended population became minor. The lower CE-like value in the inward-facing state does not indicate fewer productive conformations or less favourable ligand accommodation. Rather, CE-like describes the ability of a B10 conjugate to undergo intramolecular deformation and switch between productive compact and extended conformations; in the inward-facing GLUT5 environment, FruB10 became predominantly stabilised in the productive compact state, thereby reducing conformational switching and lowering the CE-like value.

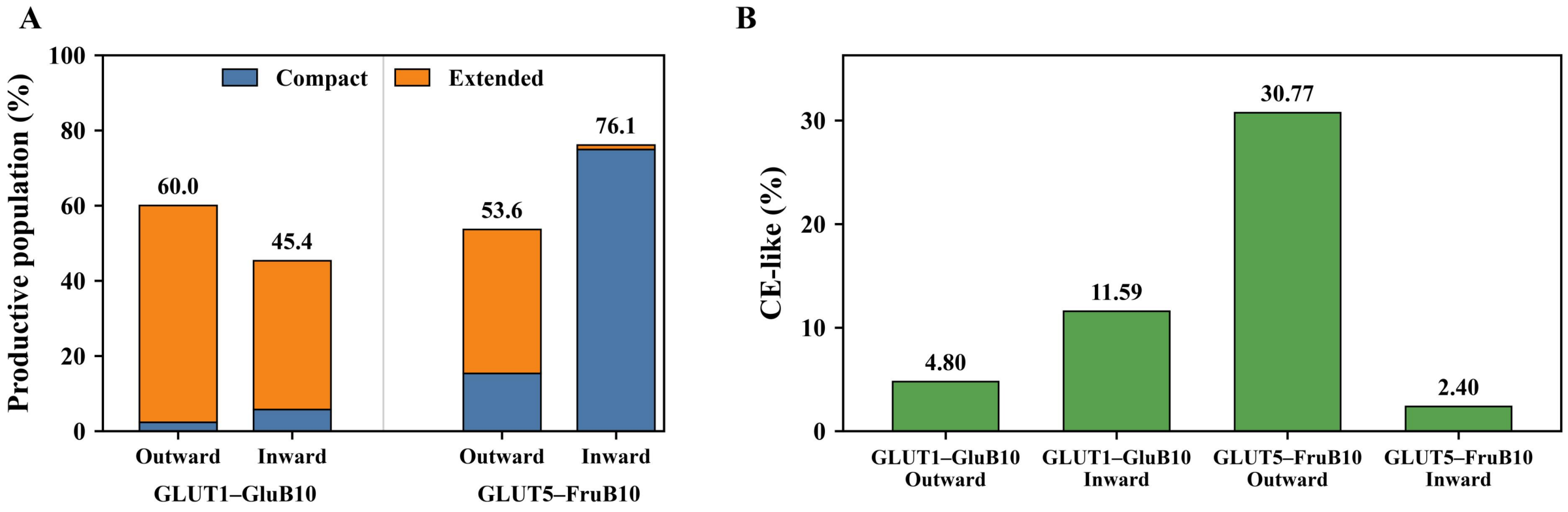

**Figure 11. Productive compact/extended populations and CE-like values for GLUT1–GluB10 and GLUT5–FruB10 in outward- and inward-facing states. The highest CE-like value is observed for outward-facing GLUT5–FruB10 (30.77%).**

This state dependence provides the molecular basis for the directional chameleonic behaviour of FruB10. The outward-facing transporter accommodates a broader productive conformational ensemble, allowing FruB10 to access both compact and extended arrangements, whereas the inward-facing environment favours a compact configuration. The conformational result is consistent with the state-dependent gating and dynamic-network responses described above and with the favourable PMF and MM/GBSA behaviour of FruB10 relative to D-fructose. The data therefore support an outward flexible-switching–inward compact-stabilisation model, in which conformational plasticity contributes to the GLUT5-specific enhancement of FruB10 without implying that greater flexibility is intrinsically favourable in every transporter state.

Considered together, the results describe two related but distinct aspects of GLUT-mediated boron transport. GluB10 and FruB10 both retain elements of native sugar recognition while accommodating the boron-containing moiety through distributed direct interactions, localised gating responses, and state-dependent collective dynamics, consistent with their PMF advantage over B12. FruB10 additionally displays a pronounced state-dependent conformational response in GLUT5, combining a balanced productive ensemble in the outward-facing state with compact-state preference in the inward-facing state. This additional conformational adaptation provides a mechanistic explanation for the particularly favourable FruB10 behaviour observed in GLUT5.

# 4. Conclusions

This study compared the molecular behaviour of sugar–boron conjugates in outward- and inward-facing GLUT1 and GLUT5. The PMF profiles provided the principal energetic result: GluB10 and FruB10 showed more favourable translocation characteristics than the corresponding dianionic B12 systems, while FruB10 also showed more favourable PMF behaviour than D-fructose in GLUT5 pathways. These comparisons support a GLUT-mediated Trojan effect for the B10 conjugates and distinguish an additional GLUT5–FruB10-specific chameleon effect.

The accompanying analyses provide mechanistic context for the PMF-defined Trojan effect. By retaining their monosaccharide recognition elements, GluB10 and FruB10 remained compatible with the native sugar-recognition environments of GLUT1 and GLUT5, enabling the attached boron clusters to access more favourable transporter-mediated translocation pathways than unconjugated B12. In contrast, the strong local electrostatic interactions of B12 were insufficient to overcome its opposing solvation cost. These results therefore support interpreting the Trojan effect as sugar-mediated recognition and accommodation of an otherwise unfavourable boron cargo, rather than as the consequence of any single favourable interaction.

Notably, we reveal a distinct chameleonic conformational adaptation mechanism for FruB10 during GLUT5 transport, which represents an additional contributor to translocation efficiency beyond the classic Trojan effect. In the outward-facing state of GLUT5, FruB10 retains conformational flexibility and can sample both compact and extended intramolecular arrangements. In contrast, the inward-facing transporter cavity preferentially stabilizes the compact, transport-competent conformation of FruB10. The lower free energy observed in the inward-facing state therefore reflects active conformational selection for a productive translocation geometry, rather than a loss of binding or transport competence. This environment-dependent intramolecular adaptation enables the boron conjugate to dynamically match the alternating structural environments of the transporter cycle, analogous to a molecular chameleon.

From a biomaterial design perspective, the presented findings in this work establish fundamental design principles for GLUT-targeted boron delivery agents for BNCT. The sugar-conjugation strategy leverages the well-documented overexpression of GLUT transporters in tumor tissues to achieve selective intracellular boron accumulation, while the chameleonic conformational adaptability provides an additional design handle to optimize transmembrane transport efficiency. Importantly, this design framework is generalizable and can be extended to the development of other nutrient transporter-mediated intracellular delivery systems for a broad range of therapeutic and diagnostic cargoes.

Looking forward, experimental validation of these computational predictions is warranted to bridge mechanistic understanding and biological performance. Specifically, in vitro vesicle transport assays, competitive inhibition studies, and cellular boron uptake measurements will be critical to quantifying the transporter selectivity and intracellular delivery efficiency of these sugar-boron conjugates in physiological systems. Further work will also explore structural optimization of boron clusters and sugar moieties to enhance GLUT isoform targeting specificity and translocation kinetics, as well as in vivo evaluation of BNCT therapeutic efficacy. Such efforts will advance the clinical translation of next-generation boron delivery biomaterials.

## Author Contributions

The manuscript was written through contributions of all authors. All authors have given approval to the last version of the manuscript.

## Notes

The authors declare no competing financial interest.

## Acknowledgements

The work was carried out at Marine Big Data Center of Institute for Advanced Ocean Study of Ocean University of China and supported by the Beijing-Changping Innovation Joint Fund Project (Grant No. L234003) of Beijing Natural Science Foundation, Fundamental Research Funds for the Central Universities (Grant No. 3002000-842364006), the Key R&D Program of Shandong Province (Grant No. 2023CXPT101), Zhoushan Oceanthink Marine Science & Technology Co., Ltd. (Grant No. 3002000-961236054100). We also thank Prof. Shimon Weiss for helpful discussions during Dr. Guangcun Shan’s visit at UCLA.